\documentclass[11pt]{iopjournal}
\usepackage[T1]{fontenc}
\usepackage{mathtools,amsthm}
\usepackage{newtxtext,newtxmath}
\usepackage[scaled=.94]{helvet}
\usepackage{ragged2e}
\usepackage[numbers,sort&compress]{natbib}
\usepackage[a4paper,textwidth=150mm,top=23mm,bottom=23mm,headheight=15pt,headsep=7mm]{geometry}
\hypersetup{hidelinks,pdftitle={Nonlinear stability of self-gravitating massive Dirac fields in the near-Minkowski regime},
 pdfauthor={Philippe G. LeFloch, Yue Ma, and Weidong Zhang}}
\newtheorem{theorem}{Theorem}
\newcommand{\R}{\mathbb R}
\newcommand{\D}{\mathcal D}

\fancyhfoffset[L]{0pt}
\renewcommand{\headrulewidth}{0pt}
\fancypagestyle{opening}{\fancyhf{}\fancyfoot[R]{\small\thepage}\renewcommand{\headrulewidth}{0pt}}
\AtBeginDocument{\justifying\setlength{\parindent}{1.15em}}

\renewcommand{\title}[1]{\vspace{4pt}\noindent{\raggedright\sffamily\bfseries\fontsize{19}{22}\selectfont #1\par}}
\renewcommand{\author}[1]{\vspace{8pt}\noindent{\sffamily\bfseries\large #1\par}\vspace{4pt}}
\renewcommand{\affil}[1]{\noindent{\small #1\par}}
\renewcommand{\email}[1]{\vspace{3pt}\noindent{\small E-mail: \href{mailto:#1}{#1}\par}}
\renewenvironment{abstract}{\par\vspace{9pt}\noindent{\sffamily\bfseries Abstract}\par\nobreak\noindent\ignorespaces}{\par}
\renewcommand{\keywords}[1]{\vspace{3pt}\noindent{\small\textsf{Keywords:} #1\par}\vspace{4pt}}
\makeatletter
\renewcommand\section{\@startsection{section}{1}{\z@}{-2.3ex \@plus -.4ex \@minus -.2ex}{.65ex}{\normalfont\sffamily\bfseries\raggedright}}
\renewcommand\subsection{\@startsection{subsection}{2}{\z@}{-1.75ex \@plus -.3ex \@minus -.2ex}{.4ex}{\normalfont\sffamily\itshape\raggedright}}
\renewcommand{\@seccntformat}[1]{\csname the#1\endcsname.\enspace}
\renewcommand{\@makecaption}[2]{\vskip\abovecaptionskip{\small\noindent\textbf{#1.}\enspace#2\par}\vskip\belowcaptionskip}
\makeatother

\renewcommand{\data}[1]{\section*{Data availability statement}#1}

\numberwithin{figure}{section}
\numberwithin{equation}{section}

\counterwithout{figure}{section}
\begin{document}
\setlength{\abovedisplayskip}{7pt plus 2pt minus 2pt}
\setlength{\belowdisplayskip}{7pt plus 2pt minus 2pt}
\setlength{\bibsep}{0pt plus .3pt}
\thispagestyle{opening}

\title{Nonlinear stability of self-gravitating massive Dirac fields in the near-Minkowski regime}

\author{Philippe G. LeFloch$^{1,*}$, Yue Ma$^2$, and Weidong Zhang$^{1,2}$}

\affil{$^1$Laboratoire Jacques-Louis Lions, Sorbonne Universit\'e and CNRS, Paris, France}

\affil{$^2$School of Mathematics and Statistics, Xi'an Jiaotong University, Xi'an, China}

\affil{$^*$Corresponding author.}

\email{contact@philippelefloch.org}


\begin{abstract}
We establish the nonlinear stability of four-dimensional Minkowski spacetime for the Einstein equations coupled to a massive Dirac field. For sufficiently small perturbations of asymptotically Euclidean reference data, all future timelike and null geodesics of the maximal development are complete. We give a uniform decay estimate for the metric perturbation in both the original and the generalized wave coordinates. Our estimates are intrinsic to the spinor bundle. A Euclidean--hyperboloidal foliation connects the flux of the Dirac current near the light cone with pointwise decay of the spinor in the timelike interior.
\end{abstract}

\section{Global evolution of a massive Dirac field under its own gravity}
In units $G=c=1$, the unknowns are a Lorentzian metric $g$ of signature $(-,+,+,+)$ and a section $\Psi$ of its complex spinor bundle. For a particle of mass $M>0$, the coupled equations are
\begin{equation}\label{eq:field}
 \mathrm{Ric}(g)-\tfrac12 R(g)g=8\pi T[g,\Psi],
 \qquad (\D_g+iM)\Psi=0 .
\end{equation}
Here $\mathrm{Ric}$ and $R$ denote the Ricci tensor and scalar curvature. With $D$ the spin connection and $X\mathbin{\cdot}$ Clifford multiplication, we use $X\mathbin{\cdot}X\mathbin{\cdot}=-g(X,X)\mathrm{Id}$ and $\D_g=g^{\alpha\beta}\partial_\alpha\mathbin{\cdot}D_{\partial_\beta}$. Repeated Greek indices are summed from $0$ to $3$. Writing $\langle\,,\,\rangle_D$ for the invariant Dirac pairing and $A_{\alpha\beta}\coloneqq\langle\Psi,\partial_\alpha\mathbin{\cdot}D_{\partial_\beta}\Psi\rangle_D$, we have
\begin{equation}
 T_{\alpha\beta}=\tfrac{i}{4}
 \big(A_{\alpha\beta}+A_{\beta\alpha}
          -\overline{A_{\alpha\beta}+A_{\beta\alpha}}\big).
\end{equation}
The bar denotes complex conjugation. Thus the source of the Einstein equations contains one covariant derivative of the spinor, while the connection in that derivative depends on the evolving metric. The Dirac equation yields $\nabla^\alpha T_{\alpha\beta}=0$, as required by the contracted Bianchi identity.

On the initial hypersurface, let $(\bar g,\bar k,\bar\Psi)$ denote the induced metric, second fundamental form, and spinor. The normal--normal and normal--tangential projections of the Einstein equation in~\eqref{eq:field} give the constraints on these data. The Dirac equation determines the normal derivative of the spinor.

\begin{theorem}[Nonlinear stability of self-gravitating massive Dirac fields]\label{th:stability}
Fix a particle mass $M>0$, a sufficiently large integer $N$, and weights $\tfrac12<\kappa<\tfrac34<\mu<\tfrac9{10}$. Let $g^\star$ be an admissible reference metric of size $\varepsilon_\star$ (section~\ref{sec:reference} below). Let the initial data $(\bar g,\bar k,\bar\Psi)$ on $\R^3$ satisfy the Einstein--Dirac constraints and the hypotheses of section~\ref{sec:norms} below. Denote by $E_g$ and $E_\Psi$ the weighted sizes of the geometric and spinor data defined there. If $\varepsilon\coloneqq\max\{\varepsilon_\star,E_g+E_\Psi\}$ is sufficiently small, the maximal globally hyperbolic spin development is future timelike and null geodesically complete. Generalized wave coordinates $(t,x)\in[1,\infty)\times\R^3$ cover the closed future of the initial slice. Writing $(\tau,y)$ for either the original coordinates $(\tilde t,\tilde x)$ or these wave coordinates, one has
\begin{equation}\label{eq:metric-decay}
 \max_{\alpha,\beta}|g_{\alpha\beta}(\tau,y)-\eta_{\alpha\beta}|
       \le C\varepsilon(1+\tau+|y|)^{-1/2+\delta}.
\end{equation}
Here $(\eta_{\alpha\beta})=\operatorname{diag}(-1,1,1,1)$, and the constants $C$ and $0<\delta<\tfrac12$ depend only on the fixed parameters and reference bounds.
\end{theorem}

Estimate~\eqref{eq:metric-decay} applies in timelike, null, and spacelike directions. The data may have nonzero gravitational mass and are subject to no symmetry condition. The proof is given in~\cite{book}.

Lindblad and Rodnianski~\cite{lindbladrodnianski} proved the stability of Minkowski spacetime in harmonic gauge, both in vacuum and for the Einstein equations coupled to a massless scalar field. Chen proved stability for the massless Einstein--Dirac system~\cite{chen}. On Minkowski spacetime, Dong, LeFloch, and Wyatt~\cite{dongleflochwyatt} proved stability of the Higgs vacuum for coupled Dirac, scalar, and gauge fields. LeFloch and Ma~\cite{lmshort,lmlong,harmonic,lm} and Ionescu and Pausader~\cite{ip} independently proved the nonlinear stability of Minkowski spacetime for the Einstein--Klein--Gordon system with a massive scalar field. Wang studied the geometry of intrinsic hyperboloids for data with a Schwarzschild exterior~\cite{wang}. For the wave--Klein--Gordon model studied by LeFloch and Ma~\cite{wk}, Ionescu and Pausader~\cite{ipmodel} proved global regularity and modified scattering for small, localized data, including data of noncompact support. For the full system, Ionescu and Pausader~\cite{ip} also determined asymptotic profiles for the metric and scalar field. Their review~\cite{ipreview} explains how the long-range coupling modifies the asymptotic phase of the massive field.\footnote{Hyperboloidal slices also serve a different purpose in the good-bad-ugly model of Gasper\'in, Gautam, Hilditch, and Va\~n\'o-Vi\~nuales~\cite{gbu}. This wave system isolates weak-null interactions of the Einstein equations in generalized harmonic gauge. Its compactified slices reach future null infinity, where logarithmic terms enter the asymptotics. Duarte~\cite{duarte} proves a hyperboloidal energy estimate on flat spacetime for the component called \emph{ugly}, with prescribed forcing. In the present massive problem the hyperboloidal interior captures decay along timelike directions, while the Euclidean end of each leaf reaches spatial infinity.}

\section{Energy norms}\label{sec:data}
\subsection{The reference metric}\label{sec:reference}
The reference $g^\star$ carries the long-range gravitational field. At spatial radius $r$, a $1/r$ mass term in the metric would contribute $\int^\infty r^{2\kappa-2}\,dr$ to the squared norm of its gradient. This integral diverges for $\kappa\geq 1/2$, which explains why the mass term is included in the reference metric.

Use the prescribed coordinates $(\tilde t,\tilde x)$, with $\tilde t\ge1$, $\tilde r=|\tilde x|$, and $\rho=1+\tilde t+\tilde r$. Put $h^\star=g^\star-\eta$. In this paragraph $\partial$ denotes a coordinate translation, $L_a=\tilde t\partial_a+\tilde x^a\partial_0$ a boost, $\Omega_{ab}=\tilde x^a\partial_b-\tilde x^b\partial_a$ a rotation, and $S=\tilde t\partial_0+\tilde x^a\partial_a$ the scaling field; all derivatives refer to the prescribed coordinates. The estimates below hold for every ordered product $P$ of these fields. Its order $p$ counts all factors, and its rank $k$ counts the factors $L_a$, $\Omega_{ab}$, and $S$. Thus $p-k$ counts the translations. For instance, $L_a\Omega_{bc}$ has type $(2,2)$ and $\partial_0 L_a\Omega_{bc}$ has type $(3,2)$. Write $\Gamma_\star^\lambda=(g^\star)^{\alpha\beta}\Gamma^\lambda_{\star\,\alpha\beta}$ for the contracted Christoffel symbols. Fix $0<\ell<\tfrac12$ and take $\theta>0$ sufficiently small in terms of $N,\kappa,\mu$. Admissibility requires the componentwise bounds
\begin{equation}\label{eq:ref}
 \begin{aligned}
 |P h^\star|&\lesssim\varepsilon_\star\rho^{-1+\theta}
                          &&(p\le N+2),\\
 |P\Gamma_\star|&\lesssim\varepsilon_\star\rho^{-2-(p-k)+\theta}
                          &&(p\le N),\\
 |P\mathrm{Ric}(g^\star)|&\lesssim\varepsilon_\star^2\rho^{-3-(p-k)}
       \begin{cases}
        \rho^\theta,&\tilde r\le2\tilde t/3,\\
        (1+|\tilde t-\tilde r|)^{-1/2},&\tilde r\ge2\tilde t/3
       \end{cases}
                          &&(p\le N).
 \end{aligned}
\end{equation}
In the band $(1-\ell)\tilde t\le\tilde r\le\tilde t/(1-\ell)$, put $e_0=\partial_{\tilde t}$ and $e_a=\partial_{\tilde x^a}+(\tilde x^a/\tilde r)\partial_{\tilde t}$, $a=1,2,3$. Require also $|\partial(h^\star(e_\alpha,e_\beta))|\lesssim\varepsilon_\star\rho^{-1}$ for $(\alpha,\beta)\ne(0,0)$ and each coordinate derivative $\partial$. All implicit constants are fixed.

An explicit example interpolates smoothly, as a function of $\tilde r/\tilde t$, from Minkowski for $\tilde r\le\tilde t/4$ to harmonic Schwarzschild of small mass $m$ for $\tilde r\ge\tilde t/2$. Both $\Gamma_\star$ and $\mathrm{Ric}(g^\star)$ vanish outside the transition shell. Within it they have respective sizes $O(|m|\rho^{-2})$ and $O(|m|\rho^{-3})$, so one may take $\varepsilon_\star=C_N|m|^{1/2}$ for $m\ne0$~\cite{book}.

\subsection{Geometric data norms}\label{sec:norms}
On $\{\tilde t=1\}$ write $(\bar g,\bar k,\bar\Psi)$ for the geometric data, and $(g^\star_0,k^\star_0)$ for the first and second fundamental forms of the reference slice. We use $\bar k(X,Y)=g(\nabla_X n,Y)$ with future unit normal $n$, and the same convention for $k^\star_0$. Set $v=\bar g-g^\star_0$, $b=\bar k-k^\star_0$ and require $v\in L^2(\R^3)$. With $w=(1+\tilde r^2)^{1/2}$ and $\|\cdot\|_2$ taken against $d\tilde x$, the two sizes in the theorem are
\begin{equation}\label{eq:data-sizes}
E_g=\sum_{j=0}^{N}\|w^{\kappa+j}\partial^j(\partial v,b)\|_2,\qquad E_\Psi=\sum_{j=0}^{N+1}\|w^{\mu+N+1}|\bar\nabla^j\bar\Psi|_{\bar g,n}\|_2.
\end{equation}
For a pair we write $\|(A,B)\|_2=\|A\|_2+\|B\|_2$.
Here $\partial^j$ includes all spatial coordinate derivatives of order $j$. On the rank-four initial spinor bundle, $\bar\nabla$ is the intrinsic spin connection. Tensor indices are contracted with $\bar g$ and spinor indices with the positive normal pairing. The wave coordinate condition fixes the remaining metric derivatives once the initial metric components with a time index have been prescribed, and the Dirac equation fixes the normal spin derivative~\cite{book}.

\section{Technical ingredients of the proof}

\subsection{A foliation reaching timelike and spatial infinity}\label{sec:leaves}
\begin{figure}[htbp]
\centering
\includegraphics{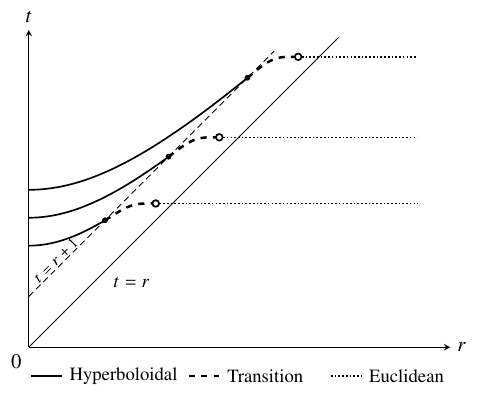}
\caption{Euclidean--hyperboloidal leaves for $s=2$, $2.55$, and $3.10$, from bottom to top. Each solid arc is a hyperboloid $t^2-r^2=s^2$. Filled dots mark $r_H(s)$ on $t-r=1$. Open circles mark $r_E(s)$, where each leaf becomes horizontal and extends to spatial infinity. The thin solid diagonal is the outgoing Minkowski cone $t=r$.}
\label{fig:leaves}
\end{figure}

Write $r\coloneqq |x|$ in the generalized wave coordinates. For a free field of mass $M$, the group speed $|\zeta|/(M^2+|\zeta|^2)^{1/2}$ at spatial frequency $\zeta$ approaches the speed of light at high frequency. For hyperboloidal estimates for the Klein--Gordon equation, see H\"ormander~\cite{hormander} and Klainerman~\cite{klainerman}. The foliation of LeFloch and Ma~\cite{hyper,modelcqg,lm} also covers the exterior, where the initial data can extend to spatial infinity. A leaf labelled by $s\geq2$ is the graph $t=T(s,r)$ given by $T(s,0)=s$ and
\begin{equation}
 \partial_r T=\frac{r\,\xi(s,r)}{\sqrt{s^2+r^2}},\qquad
 r_H(s)=\tfrac12(s^2-1),\quad r_E(s)=\tfrac12(s^2+1).
\end{equation}
The smooth cutoff $\xi$ decreases from one to zero between $r_H$ and $r_E$. The inner portion is the hyperboloid $t^2-r^2=s^2$, which meets $t=r+1$ at $r_H$. Beyond $r_E$ the leaf extends to spatial infinity at constant coordinate time (figure~\ref{fig:leaves}).

\subsection{Weighted flux of the Dirac current}
The future-directed current is defined by $-g(J[\Phi],X)=\langle\Phi,X\mathbin{\cdot}\Phi\rangle_D$. Its density relative to a future unit normal $n$ is $|\Phi|_n^2=-g(J[\Phi],n)$. To see what this flux measures, consider the flat hyperboloid $t^2-r^2=s^2$. Its future unit normal is $n=(t\partial_t+x^a\partial_a)/s$ and its volume element is $d\Sigma_s=(s/t)\,dx$. Thus, for $r>0$, writing $J^r=(x^a/r)J^a$ for the outward radial component of the current,
\begin{equation}
 -\eta(J,n)\,d\Sigma_s=\big(J^t-(r/t)J^r\big)\,dx .
\end{equation}
For a radially outgoing null current, $J^r=J^t$ and the flux per unit $dx$ is $(1-r/t)J^t$. Near the cone such a current runs almost tangent to the leaf. These definitions are independent of the local spin frame used to represent Clifford multiplication by matrices. For a spinor $\Phi$, polarization of the density $|\Phi|_n^2$ defines a positive Hermitian form $(\, ,\,)_n$. The connection preserves both Clifford multiplication and the Dirac pairing. In the divergence of $J[\Phi]$ the two mass terms from $\Phi$ and its adjoint therefore cancel. For the forced equation $(\D_g+iM)\Phi=F$, only the pairings of $\Phi$ with $F$ remain. To retain information near the cone we introduce a positive weight $w$ and write

\begin{equation}\label{eq:weight}
 \nabla_\alpha(w^2J^\alpha)
   = w^2\nabla_\alpha J^\alpha+2w\,dw(J).
\end{equation}
The boundary density on each leaf is $w^2|\Phi|_n^2$ times its induced volume form. In the exterior, $w$ increases with $r-t$. The bulk term is $-2ww'(J^r-J^t)$, where $J=J[\Phi]$. It is nonnegative wherever $\nabla(r-t)$ is future causal, as ensured by the light-bending estimate below. The flux through $t-r=1$ enters the exterior energy inequality with a positive sign and supplies the incoming flux for the interior energy with the same weight~\cite{book}.

\subsection{A Sobolev inequality for the spinor density}
The spinor analogue of the scalar Sobolev estimate involves the geometry of the leaf even before any derivatives are commuted. We differentiate the invariant density $|\Psi|_n^2$ and apply scalar Sobolev inequalities to regularizations of its square root. For a vector $X$ tangent to a leaf, differentiating the current density gives
\begin{equation}
 X(|\Psi|_n^2)=2\operatorname{Re}(D_X\Psi,\Psi)_n
                         -g(J[\Psi],\nabla_X n).
\end{equation}
Since $J$ is future causal and $\nabla_X n$ is tangent to the leaf, $|g(J,\nabla_X n)|\le |\Psi|_n^2\,|\nabla_X n|$. On a Minkowski hyperboloid, $n=(t\partial_t+x^a\partial_a)/s$ and $\nabla_X n=X/s$. In the evolving spacetime this term is estimated using the second fundamental form of the leaf.

On the hyperboloidal portion $H_s$ the boosts $B_a=t\partial_a+x_a\partial_t$ are tangent. Under the hyperboloidal metric bounds of~\cite{book}, with loss exponent $0\le d\le1$, the interior estimate reads
\begin{equation}
 (s/t)^{1/2+2d}t^{3/2}|\Psi|_n\lesssim
 \sum_{|I|\le2}\big\|(s/t)^{1/2}|\widehat B^I\Psi|_n\big\|_{L^2(H_s,dx)} .
\end{equation}
Here $\widehat B^I$ denotes a product of adapted boosts as in~\eqref{eq:adapted}. In the transition, the radial tangential derivative is $\partial_r+(\partial_rT)\partial_t$. On the Euclidean end $\Sigma_s^{\rm E}=\{t=T(s,r),\,r\ge r_E(s)\}$, the spacelikeness and metric derivative bounds of the proof yield~\cite{book}
\begin{equation}
 (1+r)w_\mu|\Psi|_n
 \lesssim\sum_{|I|\le2}
 \big\|w_\mu\,|\widehat Z^{\,I}\Psi|_n
              \big\|_{L^2(\Sigma_s^{\rm E},dx)},\qquad
 w_\mu=(2+r-t)^\mu .
\end{equation}
Here $\widehat Z^{\,I}$ is any product of adapted translations and spatial rotations, defined in~\eqref{eq:adapted} below. For $r\ge3t$ the left-hand weight is comparable to $(1+r)^{1+\mu}$. Two derivatives in weighted $L^2$ thus give a pointwise gain at spatial infinity.

\subsection{Using the mass in the timelike interior}
Applying $\D_g-iM$ and using the spinorial Lichnerowicz formula gives $(\Box_g^S-M^2)\Psi=\tfrac14R(g)\Psi$~\cite{book}. Here $\Box_g^S$ is the metric trace of the spinor Hessian. 

Let $s=(t^2-r^2)^{1/2}$ in the flat interior. For a Cartesian component $u$ of a free spinor, put $v=s^{3/2}u$. The rescaling removes the first derivative in the hyperbolic radial equation and gives
\begin{equation}
 \partial_s^2v+M^2v=s^{-2}(\Delta_{\mathbb H^3}v+\tfrac34v)=:f .
\end{equation}
Here $\partial_s$ is taken at fixed $y=x/s$. In these coordinates the scalar Laplacian on the unit hyperboloid is $\Delta_{\mathbb H^3}=(\delta^{ab}+y^ay^b)\partial_{y^a}\partial_{y^b}+3y^a\partial_{y^a}$. This is the tangential operator in the flat model. For the evolving metric we decompose $\Box_g^S$ in the frame adapted to the leaves: two normal spin derivatives give the evolution along timelike curves, while the tangential spinorial Hessian and the frame and curvature terms enter the forcing. Along a ray of fixed $x/t$, starting at $s=s_0>0$, set $A=(|\partial_s v|^2+M^2|v|^2)^{1/2}$. The equation for $v$ gives $A(s)\le A(s_0)+\int_{s_0}^s |f(\sigma)|\,d\sigma$. Since $M|v|\le A$, we obtain
\begin{equation}
 M s^{3/2}|u(s)|\le A(s_0)+\int_{s_0}^s |f(\sigma)|\,d\sigma .
\end{equation}
If $\int_{s_0}^{\infty}|f(\sigma)|\,d\sigma$ is uniformly bounded along these rays, then $u=O(s^{-3/2})$. For $r\le\lambda t$ with $0<\lambda<1$ fixed, $s\ge t\sqrt{1-\lambda^2}$, giving $u=O(t^{-3/2})$. In the curved spacetime one integrates along curves orthogonal to the leaves and uses spin parallel transport to compare fibers. Variations of the normal and curvature enter the forcing. As the curves approach the cone, conversion to coordinate derivatives costs powers of $t/s$.

\subsection{Light bending near the Minkowski cone}
Let $q=t-r$ and $B=g^{-1}(dq,dq)$ in the generalized wave chart. Kauffman and Lindblad~\cite{kauffmanlindblad} use a modified radial coordinate adapted to the outgoing Schwarzschild cones. Our construction~\cite{book} extends this approach to any admissible reference metric: the radial correction is chosen at the decay scale of the metric perturbation to enforce the light-bending condition. It preserves time and angles. For $\theta>0$ it replaces the radius by\begin{equation} r=\tilde r+C_m\,\chi(\tilde r/\tilde t)\,\tilde r^\theta/\theta,\qquad t=\tilde t .\end{equation} The smooth cutoff $\chi$ vanishes below $1/2$ and equals one above $5/8$. Near the cone the radial derivative is therefore $1+C_m\tilde r^{-1+\theta}$. For positive perturbation size we choose $C_m<0$, with magnitude large enough relative to the reference perturbation to make $dq$ timelike near the cone. The interior chart is unchanged. For the evolving metric the proof propagates $B<0$ on the transition and Euclidean portions $r\ge r_H(s)$ of each leaf $s\ge8$. There the level sets of $q$ are spacelike. On the hyperboloidal side near the cone the proof controls the positive part $B_+=\max(B,0)$ relative to $(s/t)^2$. This one-sided estimate keeps the leaves spacelike and suffices for the integration along their normals~\cite{book}.

\begin{figure}[htbp]
\centering
\includegraphics[width=.72\linewidth]{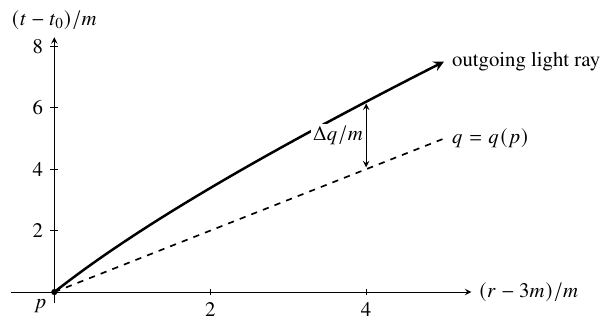}
\caption{An outgoing radial light ray from $p=(t_0,3m)$ in harmonic Schwarzschild coordinates. The dashed line is the level surface of $q=t-r$ through $p$. Along the ray, $dt/dr=(r+m)/(r-m)>1$, so the vertical separation at fixed $r$ is $\Delta q=q-q(p)=2m\log((r-m)/(2m))$. Thus even outgoing light crosses these surfaces toward increasing $q$.}
\label{fig:bend}\end{figure}

A Schwarzschild end of gravitational mass $m>0$ illustrates the sign before any coordinate adjustment. In harmonic Schwarzschild coordinates $g_{tt}=-(r-m)/(r+m)$, $g_{rr}=(r+m)/(r-m)$, and $g_{tr}=0$. Consequently
\begin{equation}\label{eq:bend}
   g_{\rm Sch}^{-1}(dq,dq)=-\frac{4mr}{r^2-m^2},\qquad
   \lim_{r\to\infty}-r\,g_{\rm Sch}^{-1}(dq,dq)=4m .
\end{equation}
Figure~\ref{fig:bend} shows how an outgoing light ray crosses the spacelike levels of $q$.

\subsection{Order and rank in the commuted equations}
Let $\mathcal L_X^{\mathrm K}$ denote the Kosmann spinorial Lie derivative. With our Clifford convention, the adapted derivative satisfies $\widehat X\Phi=\mathcal L_X^{\mathrm K}\Phi+\tfrac14(\mathrm{div}_g X)\Phi$. The divergence term comes from the symmetric part of $\nabla X$ in the following formula:
\begin{equation}\label{eq:adapted}
 \widehat X\Phi=D_X\Phi-\tfrac14\,g^{\alpha\beta}
        \partial_\alpha\mathbin{\cdot}(\nabla_{\partial_\beta}X)
                                   \mathbin{\cdot}\Phi .
\end{equation}
Apply the weighted energy identity to $\Phi=\widehat Z^{\,I}\Psi$, where $\widehat Z^{\,I}$ is a product of adapted translations, rotations, and boosts. Its source is $F_I=[\D_g,\widehat Z^{\,I}]\Psi$. Write $\pi=\mathcal L_Xg$, with indices raised by $g$, and let $\Box_g X$ be the metric trace of the vector Hessian. In our convention for $\D_g$, the full commutator is~\cite{book}
\begin{equation}
 [\widehat X,\D_g]\Phi=-\tfrac12\pi^{\alpha\beta}\partial_\alpha\mathbin{\cdot}D_{\partial_\beta}\Phi
 -\tfrac14\big(\mathrm{Ric}(X,\cdot)^\sharp+\Box_g X\big)\mathbin{\cdot}\Phi .
\end{equation}
Here $\sharp$ raises a covector index. Only the deformation tensor multiplies a derivative of $\Phi$. In particular, for a Minkowski boost both terms vanish.

The induction distinguishes the \emph{order} of $\widehat Z^{\,I}$, counting all its factors, from its \emph{rank}, counting only rotations and boosts. For example $[\partial_t,B_a]=\partial_a$ on functions, so commuting a translation past a boost lowers the rank. The corresponding spinor commutators have curvature terms. Tracking rank allows a high derivative of a metric coefficient to be paired with a spinor factor carrying fewer rotations and boosts. A second identity identifies the direction of differentiation in the commuted source. For any vector field $V$, Clifford compatibility and the Clifford relation give
\begin{equation}
 \D_g(V\mathbin{\cdot}\Phi)+V\mathbin{\cdot}\D_g\Phi
 =-2D_V\Phi+ g^{\alpha\beta}\partial_\alpha\mathbin{\cdot}(\nabla_{\partial_\beta}V)\mathbin{\cdot}\Phi .
\end{equation}
When $V$ is formed from a component of $\pi$, this formula separates the directional derivative $D_V\Phi$ from terms in which the derivative falls on the metric coefficient. The generalized wave coordinate identities and the spacetime integral in~\eqref{eq:weight} control the transverse components of these products near the cone.

\subsection{The spinor source in the metric equations}
In generalized wave coordinates the Einstein equations form a system of quasilinear wave equations for the metric components. Subtracting the reduced equation evaluated on $g^\star$ separates its known Ricci and coordinate errors from the terms driven by the matter field.

The metric estimates retain the null and quasi-null structures of the massive scalar problem~\cite{lm}. For the quasi-null terms, the gain depends on which metric component is estimated. In the region $r\ge3t/4$, projecting one free index tangentially to the cone gives a tangential derivative at quadratic order~\cite{book}. Inside the cone its radial tangent $L\coloneqq\partial_r+\partial_t$ and the hyperboloidal tangent $Y\coloneqq\partial_r+(r/t)\partial_t$ satisfy $L-Y=(1-r/t)\partial_t$. Since $1-r/t=(s/t)^2/(1+r/t)$, two unrestricted derivatives in the corresponding hyperboloidal component carry a factor $(s/t)^2$. The wave coordinate identities control the remaining transverse metric derivatives.

On commuting the Einstein equation, the matter source contains products of the form $D^j\Psi\,D^{k+1}\Psi$ with the indices distributed between the two factors. We estimate the lower-order factor pointwise and the higher-order factor in energy. Towards the cone, the directional estimates and the integrated current bound take its place. Conversely, the improved metric estimates control the connection, the deformation of the normal, and the source $F_I$ in the spinor equation. These estimates improve the matter and metric bounds on the same slab of leaves.

The improved bootstrap estimates allow energy bounds growing as $s^\delta$, with constants independent of the final leaf. This gives continuation past any finite final leaf. To obtain completeness, let $h=g-\eta$ in the working chart. Along any future causal curve $c(t)$, the null structure gives the uniform estimate
\begin{equation}
 \int_{t_1}^{t_2}|(\partial_t h)(v,v)|\,dt\le C\varepsilon,\qquad v=dc/dt .
\end{equation}
For a geodesic $\gamma(\lambda)$ with affine parameter $\lambda$, its energy $E=-g(d\gamma/d\lambda,\partial_t)$ satisfies $|d\log E/dt|\le|(\partial_t h)(v,v)|$. Thus $E$ stays comparable to its initial value. Since $dt/d\lambda$ is comparable to $E$, it remains bounded above. Hence the affine parameter tends to infinity with $t$~\cite{book}.

\ack{
P G LeFloch was supported by the Agence Nationale de la Recherche through
project Einstein-PPF (ANR-23-CE40-0010-02) and by the European Union through
the MSCA Staff Exchanges project Einstein--Waves (grant agreement No.~101131233).
Y Ma was supported by the Shaanxi Provincial Basic Science Research Fund (Mathematics and Physics), grants 22JSZ003 and 23JSY032. W Zhang was supported by the China Scholarship Council, project 202406280362.

\par\noindent\textit{AI disclosure.} After we had written the first version, we used ChatGPT 6 to help improve the flow of its presentation, and to make all the figures.}

\data{The results are analytical, and there is no data associated with this research.}

\bibliographystyle{cqg-letter}
\bibliography{cqg-references}

\begin{thebibliography}{20}

\bibitem{chen}
Chen X 2025 \href{https://doi.org/10.4310/atmp.250611221930}{Global stability
  of {Minkowski} spacetime for a spin-$1/2$ field} \textit{Adv. Theor. Math.
  Phys.} \textbf{29} 485--556

\bibitem{dongleflochwyatt}
Dong S, LeFloch P~G, and Wyatt Z 2021
  \href{https://doi.org/10.1007/s00023-020-00955-9}{Global evolution of the
  {$U(1)$} {Higgs} boson: nonlinear stability and uniform energy bounds}
  \textit{Ann. Henri Poincar{\'e}} \textbf{22} 677--713

\bibitem{duarte}
Duarte M 2025 \href{https://doi.org/10.1007/s10714-025-03389-y}{Energy
  estimates for the good-bad-ugly model} \textit{Gen. Relativ. Gravit.}
  \textbf{57} 56

\bibitem{gbu}
Gasper{\'i}n E, Gautam S, Hilditch D, and Va{\~n}{\'o}-Vi{\~n}uales A 2020
  \href{https://doi.org/10.1088/1361-6382/ab5f21}{The hyperboloidal numerical
  evolution of a good-bad-ugly wave equation} \textit{Class. Quantum Grav.}
  \textbf{37} 035006

\bibitem{hormander}
H{\"o}rmander L 1997 \textit{Lectures on Nonlinear Hyperbolic Differential
  Equations} (Math{\'e}matiques \& Applications vol 26) (Berlin: Springer)

\bibitem{ipmodel}
Ionescu A~D and Pausader B 2019
  \href{https://doi.org/10.1007/s10114-019-8413-6}{On the global regularity for
  a wave--{Klein--Gordon} coupled system} \textit{Acta Math. Sin. (Engl. Ser.)}
  \textbf{35} 933--986

\bibitem{ipreview}
Ionescu A~D and Pausader B 2020 \href{https://doi.org/10.1090/qam/1555}{Global
  regularity of solutions of the {Einstein--Klein--Gordon} system: a review}
  \textit{Quart. Appl. Math.} \textbf{78} 277--303

\bibitem{ip}
Ionescu A~D and Pausader B 2022
  \textit{\href{https://doi.org/10.23943/princeton/9780691233055.001.0001}{The
  {Einstein--Klein--Gordon} Coupled System: Global Stability of the {Minkowski}
  Solution}} (Annals of Mathematics Studies vol 213) (Princeton, NJ: Princeton
  University Press)

\bibitem{kauffmanlindblad}
Kauffman C and Lindblad H 2023
  \href{https://doi.org/10.1007/s00023-023-01331-z}{Global stability of
  {Minkowski} space for the {Einstein--Maxwell--Klein--Gordon} system in
  generalized wave coordinates} \textit{Ann. Henri Poincar{\'e}} \textbf{24}
  3837--3919

\bibitem{klainerman}
Klainerman S 1985 \href{https://doi.org/10.1002/cpa.3160380512}{Global
  existence of small amplitude solutions to nonlinear {Klein--Gordon} equations
  in four space-time dimensions} \textit{Comm. Pure Appl. Math.} \textbf{38}
  631--641

\bibitem{hyper}
LeFloch P~G and Ma Y 2014 \textit{\href{https://doi.org/10.1142/9427}{The
  Hyperboloidal Foliation Method}} (Series in Applied and Computational
  Mathematics vol 2) (Singapore: World Scientific)

\bibitem{wk}
LeFloch P~G and Ma Y 2016 \href{https://doi.org/10.1007/s00220-015-2549-8}{The
  global nonlinear stability of {Minkowski} space for self-gravitating massive
  fields. The wave--{Klein--Gordon} model} \textit{Commun. Math. Phys.}
  \textbf{346} 603--665

\bibitem{lmshort}
LeFloch P~G and Ma Y 2016 \href{https://doi.org/10.1016/j.crma.2016.07.008}{The
  global nonlinear stability of {Minkowski} space for the {Einstein} equations
  in the presence of a massive field} \textit{C. R. Math. Acad. Sci. Paris}
  \textbf{354} 948--953

\bibitem{lmlong}
LeFloch P~G and Ma Y 2017 \textit{\href{https://doi.org/10.1142/10730}{The
  Global Nonlinear Stability of {Minkowski} Space for Self-Gravitating Massive
  Fields}} (Series in Applied and Computational Mathematics vol 3) (Singapore:
  World Scientific)

\bibitem{harmonic}
LeFloch P~G and Ma Y 2022
  \href{https://doi.org/10.4171/PM/2084}{{Einstein--Klein--Gordon} spacetimes
  in the harmonic near-{Minkowski} regime} \textit{Port. Math.} \textbf{79}
  343--393

\bibitem{modelcqg}
LeFloch P~G and Ma Y 2023
  \href{https://doi.org/10.1088/1361-6382/acde31}{Nonlinear stability of
  self-gravitating massive fields. A wave--{Klein--Gordon} model}
  \textit{Class. Quantum Grav.} \textbf{40} 154001

\bibitem{lm}
LeFloch P~G and Ma Y 2024
  \href{https://doi.org/10.1007/s40818-024-00172-1}{Nonlinear stability of
  self-gravitating massive fields} \textit{Ann. PDE} \textbf{10} 16

\bibitem{book}
LeFloch P~G, Ma Y, and Zhang W 2026 \textit{The Global Nonlinear Stability of
  {Minkowski} Spacetime with Self-Gravitating Massive {Dirac} Fields}
  \href{https://arxiv.org/abs/2510.20626}{arXiv:2510.20626}

\bibitem{lindbladrodnianski}
Lindblad H and Rodnianski I 2010
  \href{https://doi.org/10.4007/annals.2010.171.1401}{The global stability of
  {Minkowski} space-time in harmonic gauge} \textit{Ann. of Math.} \textbf{171}
  1401--1477

\bibitem{wang}
Wang Q 2020 \href{https://doi.org/10.4310/jdg/1586224841}{An intrinsic
  hyperboloid approach for {Einstein Klein--Gordon} equations} \textit{J.
  Differential Geom.} \textbf{115} 27--109

\end{thebibliography}

\end{document}